\documentclass[a4paper,fleqn]{cas-dc}

\usepackage[numbers]{natbib}
\usepackage{subfigure}

\def\tsc#1{\csdef{#1}{\textsc{\lowercase{#1}}\xspace}}
\tsc{WGM}
\tsc{QE}

\begin{document}
\let\WriteBookmarks\relax
\def\floatpagepagefraction{1}
\def\textpagefraction{.001}

\shorttitle{RA-HMIL for Lung Ultrasound Diagnosis}    

\shortauthors{Jin Yang et al.}  

\title [mode = title]{Foundation Model-Enhanced Reliability-Aware Hierarchical Multiple Instance Learning for Lung Ultrasound Diagnosis}

%

\author[1]{Jin Yang}\ead{jin.yang@mountsinai.org}

\author[1]{Benjamin Tran}

\author[1]{Jing Wang}



\author[1]{Ming Chao}

\author[1]{Tian Liu}
\cormark[1]
\ead{tian.liu@mountsinai.org}

\affiliation[1]{organization={Department of Radiation Oncology},
            addressline={Icahn School of Medicine at Mount Sinai}, 
            city={New York},
            postcode={10029}, 
            state={NY},
            country={USA}}

\begin{abstract}
Lung ultrasound (LUS) has considerable potential for assessing pulmonary abnormalities and diagnosing lung diseases. However, automated patient-level LUS diagnosis remains challenging because clinical examinations involve variable numbers of video clips acquired from different anatomical regions, each containing temporally ordered frames with varying diagnostic relevance and representation reliability. Existing approaches often fail to capture this hierarchical spatiotemporal structure and to account for the heterogeneous quality of ultrasound observations. We propose a Reliability-Aware Hierarchical Multiple Instance Learning (RA-HMIL) framework for weakly supervised patient-level LUS diagnosis. A pretrained ultrasound foundation model extracts domain-specific frame representations, a temporal Transformer models within-clip dependencies, and a spatial Transformer captures relationships among clips from different anatomical regions. To account for the heterogeneity of ultrasound observations, we introduce energy-based relative reliability estimation at the frame and clip levels, which is incorporated into attention-based aggregation so that diagnostic relevance and evidence strength are considered jointly. RA-HMIL is trained using only patient-level labels and handles variable numbers of frames and clips through masked hierarchical aggregation. We evaluated it on two public datasets and two binary diagnostic tasks: COVID-19 detection among suspected patients (COVID-BLUeS, 63 patients) and discrimination of abnormal from healthy lungs (OpenPOCUS, 226 patients). RA-HMIL outperformed seven representative MIL methods, reaching AUCs of $89.80\%$ and $88.84\%$, respectively, and ultrasound-specific foundation model features outperformed three conventional backbones. Frame- and clip-level attention weights and within-bag reliability estimates offer interpretable insight into the observations contributing to each prediction. These results indicate the potential of combining ultrasound-specific foundation models, hierarchical spatiotemporal modeling, and reliability-aware aggregation for robust and interpretable patient-level LUS diagnosis.
\end{abstract}


\maketitle

\section{Introduction}
Lung ultrasound (LUS) has emerged as a valuable bedside imaging modality for assessing pulmonary abnormalities because it is non-invasive, radiation-free, portable, relatively inexpensive, and suitable for repeated point-of-care examinations \cite{volpicelli2012international,marini2021lung,nazarian2025advances}. Compared with chest computed tomography (CT), which requires patient transportation and ionizing radiation, LUS offers a practical approach for serial assessment \cite{zieleskiewicz2020comparative,yang2026lung}. It has been investigated for pulmonary edema, pneumonia, pleural abnormalities, and COVID-19-related lung involvement \cite{zieleskiewicz2020comparative,demi2023new}. Characteristic sonographic findings, such as B-line patterns, pleural-line irregularities, consolidations, and pleural effusions, provide clinically relevant information about underlying pathology \cite{fischer2022lung,chilakabathina2025diagnostic,yang2026lung}. However, reliable interpretation remains challenging because these findings are indirect manifestations of pulmonary disease and vary with anatomical location, acquisition technique, disease severity, and operator experience \cite{kristensen2014ultrasonography,demi2023new}. Overlapping sonographic patterns across conditions further complicate diagnosis, and early or mild disease may present with subtle, spatially heterogeneous abnormalities \cite{demi2023new,ma2021canadian}. These challenges motivate automated, reproducible LUS-based diagnostic approaches that can support clinical decision-making and consistent assessment of pulmonary abnormalities.

\begin{figure*}[!t]
    \centering
    \begin{subfigure}
        \centering
        \includegraphics[width=0.9\linewidth]{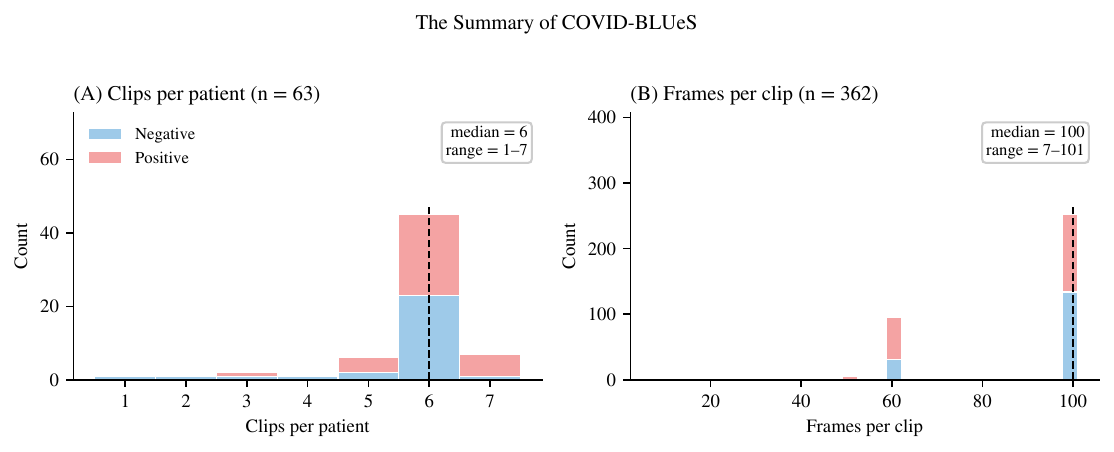}
    \end{subfigure}

    \begin{subfigure}
        \centering
        \includegraphics[width=0.9\linewidth]{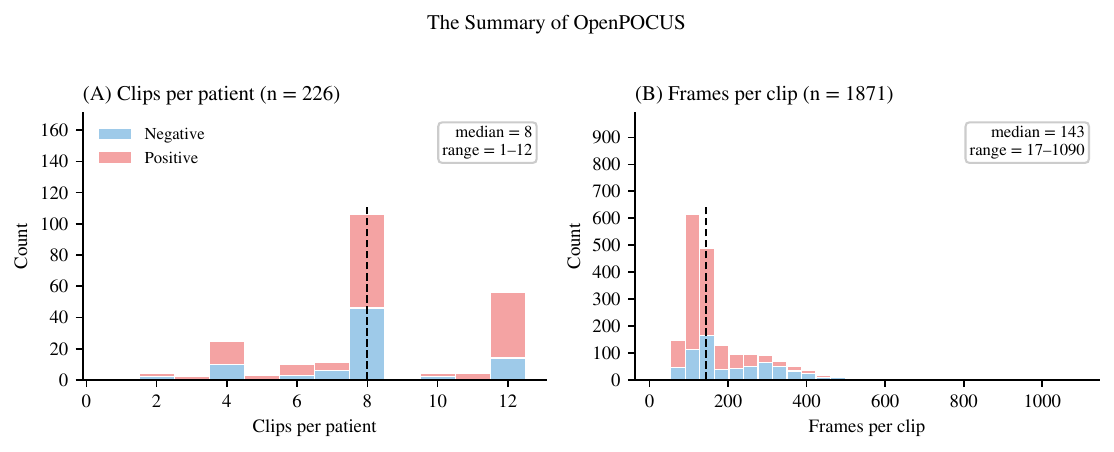}
    \end{subfigure}
    \caption{Composition of the COVID-BLUeS and OpenPOCUS datasets. (A) Number of lung ultrasound clips per patient. (B) Number of frames per clip. Bars are stacked by patient-level class. In COVID-BLUeS (COVID-19 detection), positive indicates PCR-confirmed COVID-19 (33 patients) and negative indicates a suspected patient with a negative PCR result (30 patients). In OpenPOCUS (abnormal versus healthy), positive indicates a patient diagnosed with any pulmonary abnormality (143 patients) and negative indicates healthy control (83 patients). In panel (B), each clip inherits the label of its patient. Dashed lines mark the medians.}
    \label{fig:dataset}
\end{figure*}

A major methodological challenge in applying machine learning (ML) and deep learning (DL)-based models to LUS diagnosis is the substantial heterogeneity of clinical acquisition protocols. In routine practice, patients may undergo different numbers of ultrasound video clips, with individual clips acquired from different anatomical scanning zones, such as the anterior, lateral, and posterior lung fields \cite{lichtenstein2014lung,wiedemann2025covid,kumar2026creation}. Moreover, each video clip may contain a different number of frames and have a different duration \cite{marini2021lung,kerdegari2021b,royse2023three}. Consequently, a patient's LUS examination is inherently hierarchical: multiple frames constitute an individual video clip, multiple video clips correspond to different anatomical regions, and the collection of all acquired clips collectively represents the patient's pulmonary condition. Importantly, this variability reflects real-world clinical practice rather than simply technical noise and should therefore be explicitly considered when developing automated diagnostic models. For example, patients from COVID-BLUeS and OpenPOCUS datasets have variable numbers of LUS clips, and each clip has variable numbers of frames \cite{wiedemann2025covid,kumar2026creation} (Figure \ref{fig:dataset}).

Conventional convolutional neural network (CNN)- and Vision Transformer (ViT)-based classifiers are primarily designed for individual images or predefined video clips and therefore do not inherently model the variable number of video clips acquired during a patient-level LUS examination \cite{he2016deep, dosovitskiy2021image,bertasius2021space,arnab2021vivit}. Independently classifying each clip followed by simple averaging or majority voting may fail to capture complementary diagnostic information across anatomical regions and may implicitly treat diagnostically informative and non-informative scans equally. In clinical LUS examinations, pulmonary abnormalities can be spatially heterogeneous, with pathological findings localized to only a subset of scanned regions while other regions exhibit normal or relatively spared lung patterns. For example, LUS studies of pneumonia have demonstrated substantial variation in the distribution of abnormalities across anterior, lateral, and posterior lung zones, with normal or spared regions occurring alongside abnormal areas \cite{yasukawa2021point,peng2020findings}. Therefore, an effective patient-level diagnostic framework should integrate heterogeneous observations across multiple clips while identifying the anatomical regions and observations that provide the most relevant diagnostic evidence.

Multiple Instance Learning (MIL) provides a natural solution to this challenge. MIL, introduced for drug-activity prediction \cite{dietterich1997solving}, has been widely adopted in histopathology \cite{ilse2018attention,campanella2019clinical,lu2021data}. MIL has subsequently been applied to medical imaging problems in which multiple image observations are associated with a single patient-level label \cite{xue2021modality}. The formulation is particularly well suited to multi-zone LUS examinations. Individual LUS video clips can be considered instances, while the complete LUS examination from a patient is represented as a bag containing multiple instances, with a single diagnostic label available at the patient level rather than for each constituent clip. This formulation closely reflects clinical practice, in which a diagnosis is established for the patient as a whole, whereas pathological findings may be localized to only a subset of the scanned anatomical zones. Thus, the presence of characteristic LUS abnormalities, such as abnormal B-line patterns, pleural irregularities, or consolidations, in a subset of clinically relevant scans can collectively provide evidence for a patient-level diagnosis.

However, effective MIL for LUS should account for the fact that ultrasound video clips contain both spatially and temporally structured information. Treating each clip as an independent instance and compressing it directly into a single representation may discard important temporal relationships between consecutive frames \cite{arntfield2021automation,lee2025luv}. Similarly, treating clips independently during patient-level aggregation may ignore relationships between scans acquired from different anatomical regions \cite{xue2021modality}. Furthermore, conventional image encoders may not fully exploit the characteristics of LUS data, particularly when training data with detailed frame- or clip-level annotations are limited \cite{kang2025urfm}. These challenges motivate a framework that jointly addresses representation learning, temporal modeling within individual videos, and spatial modeling across multiple ultrasound scans.

To address these challenges, we propose a Reliability-Aware Hierarchical Multiple Instance Learning (RA-HMIL) framework for weakly supervised patient-level LUS diagnosis. A pretrained ultrasound foundation model extracts frame-level representations, which are contextualized by a temporal Transformer within each clip and a spatial Transformer across clips acquired from different anatomical regions. At both levels, energy-based reliability estimates are incorporated into attention-based aggregation to jointly account for the diagnostic relevance and evidential reliability of individual observations. The framework accommodates variable numbers of frames and clips and is trained using patient-level labels without requiring frame- or clip-level annotations. Unlike conventional hierarchical MIL approaches that primarily weight instances according to task relevance, RA-HMIL additionally modulates their contributions according to representation reliability.

We evaluated RA-HMIL on COVID-19 detection (COVID-BLUeS) \cite{wiedemann2025covid} and abnormal-versus-healthy classification (OpenPOCUS) \cite{kumar2026creation}, comparing it with seven representative MIL methods and three conventional feature extractors. Experimental results demonstrate that RA-HMIL achieved superior overall diagnostic performance across the evaluated tasks, with consistent improvements in discrimination and classification effectiveness. Additional comparisons with conventional feature extractors demonstrate the benefits of incorporating ultrasound-specific foundation model representations into the proposed framework. These findings support the effectiveness of integrating domain-specific representation learning, hierarchical spatiotemporal modeling, and reliability-aware aggregation for patient-level LUS diagnosis. Collectively, RA-HMIL provides a potential approach for robust and interpretable automated analysis of heterogeneous LUS examinations. The main contributions are summarized as follows:
\begin{itemize}
    \item \textbf{Ultrasound foundation model-enhanced representation learning}: We develop a foundation model-enhanced framework that leverages ultrasound-specific pretrained representations to extract domain-relevant visual features from individual LUS frames, providing a more suitable representation for downstream pulmonary diagnosis than conventional natural-image-pretrained feature extractors.
    \item \textbf{Hierarchical spatiotemporal modeling of LUS examinations}: We introduce a hierarchical Transformer-based architecture that captures temporal dependencies among frames within individual video clips and spatial relationships among clips acquired from different anatomical scanning zones. This design reflects the hierarchical structure of clinical LUS examinations and enables comprehensive patient-level feature representation.
    \item \textbf{Reliability-aware hierarchical multiple instance learning}: We propose an energy-based reliability estimation mechanism at both frame and clip levels and integrate the estimated reliability into attention-based feature aggregation. By explicitly considering both diagnostic relevance and representation reliability, the proposed approach enables more informed aggregation of heterogeneous ultrasound observations and distinguishes informative instances from potentially unreliable representations.
    \item We evaluated RA-HMIL on two public LUS datasets. It achieved higher AUC than seven MIL baselines, and ultrasound-specific features outperformed three conventional extractors within the framework.
\end{itemize}

\section{Related works}
\subsection{Multiple Instance Learning in Medical Image Analysis}
MIL is a weakly supervised learning paradigm in which a collection of instances is represented as a bag and assigned a single bag-level label, without requiring labels for individual instances \cite{dietterich1997solving,carbonneau2018multiple}. This formulation is particularly suitable for medical imaging, where diagnostic labels are commonly available at the patient or examination level while obtaining detailed annotations for individual images, regions, or frames can be labor-intensive \cite{quellec2017multiple,cheplygina2019not}. Attention-based MIL further enables the model to learn the relative importance of individual instances when constructing a bag-level representation, providing an effective and interpretable aggregation mechanism \cite{ilse2018attention}. MIL has been widely applied to medical image analysis, particularly for whole-slide pathology, where large numbers of image patches are aggregated to predict patient-level diagnoses \cite{campanella2019clinical,lu2021data}. It has also been explored for LUS-based patient assessment. For example, Xue et al. \cite{xue2021modality} proposed a dual-level supervised attention-based MIL framework that aggregates heterogeneous LUS images and videos acquired from multiple lung zones into patient-level representations for COVID-19 severity assessment. Their framework demonstrates the suitability of MIL for integrating multi-zone LUS observations and further combines the resulting LUS representation with clinical information using modality-alignment contrastive learning \cite{xue2021modality}. This study demonstrates the potential of MIL for handling heterogeneous LUS observations while avoiding exhaustive instance-level annotation.

However, conventional MIL generally treats instances as an unordered collection and does not explicitly model relationships among instances. This limitation is particularly relevant to LUS, where an examination contains temporally ordered frames within each video and multiple scans acquired from different anatomical locations. Thus, explicitly modeling these dependencies allows a model to exploit complementary diagnostic information across frames and anatomical regions that independent instance aggregation cannot capture.

\subsection{Lung Ultrasound for Diagnosis}
Lung ultrasound (LUS) provides point-of-care information about pulmonary abnormalities through findings such as B-lines, pleural-line abnormalities, consolidations, and pleural effusions \cite{volpicelli2012international,llamas2017accuracy}. However, the appearance and visibility of these findings vary across anatomical regions, acquisition views, operators, and examination conditions; individual frames may also contain artifacts or provide only partial visualization of pathology. These characteristics motivate patient-level approaches that integrate information across temporally ordered frames and multiple anatomical regions.

\subsection{Energy Model for Uncertainty Quantification}
Uncertainty and reliability estimation are important for trustworthy medical imaging AI, particularly when input observations are ambiguous, noisy, or substantially different from the training distribution \cite{zou2023review}. Energy-based modeling provides an alternative to conventional softmax confidence for characterizing the evidence encoded in model predictions. The energy score, typically derived from the log-sum-exp of class logits, has demonstrated effectiveness in distinguishing in-distribution from out-of-distribution samples, particularly in situations where softmax probabilities may remain overconfident for unfamiliar inputs \cite{liu2020energy}. Energy-based scores have subsequently been explored for identifying source-dissimilar samples in domain adaptation and active learning \cite{xie2022active,yang2026active1,yang2026active2}, as well as for open-world recognition and confidence estimation \cite{wang2021energy}. These studies suggest that the aggregate evidence encoded by classifier logits can provide a useful signal for assessing the reliability of model predictions and learned representations. 

However, existing energy-based approaches have primarily focused on characterizing uncertainty or reliability at the sample or prediction level, providing limited consideration of individual instances within hierarchical medical imaging examinations. This limitation is particularly relevant to LUS, where frames and clips from the same patient may differ substantially in image quality, anatomical coverage, and diagnostic evidence. Consequently, attention weights alone may not adequately distinguish diagnostically relevant observations from those with unreliable representations. These considerations motivate extending energy-based reliability estimation to individual frames and clips, complementing attention-based relevance estimation by jointly considering the diagnostic importance and evidential reliability of observations during hierarchical feature aggregation.

\section{Methods}
\subsection{Problem Formulation}
We formulate LUS-based patient-level diagnosis as a hierarchical MIL problem for classification. Each patient $p$ from an ultrasound study consists of a variable number of ultrasound clips $\mathcal{C}$, and these clips may demonstrate spatial correlations since they are collected from different anatomical regions or views following ultrasound protocols. Thus, the LUS examination of the patient $p$ from this study is represented as
\begin{align}
    \mathcal{X}_p = \left\{\mathcal{C}^p_1,\ldots,\mathcal{C}^p_{K_p}\right\},
\end{align}
where $K_p$ denotes the number of clips collected from this patient. Each clip contains a variable number of frames $\mathcal{F}$ with a temporal order, and the $k-$th clip of patient $p$ is represented as
\begin{align}
    \mathcal{C}^p_k=\left\{\mathcal{F}^{p,k}_1,\ldots,\mathcal{F}^{p,k}_{N_k}\right\}
\end{align}
where $N_k$ denotes the number of frames in this clip.

Only a diagnosis result for each patient is accessible, and utilized as a patient-level label $y_p$ for training. Lung diseases are diagnosed via sparse frame-level patterns, while no frame-level or clip-level annotations are assumed. 

\subsection{Overall Methodology}
\begin{figure*}[!ht]
	\centering
	\includegraphics[width=\linewidth]{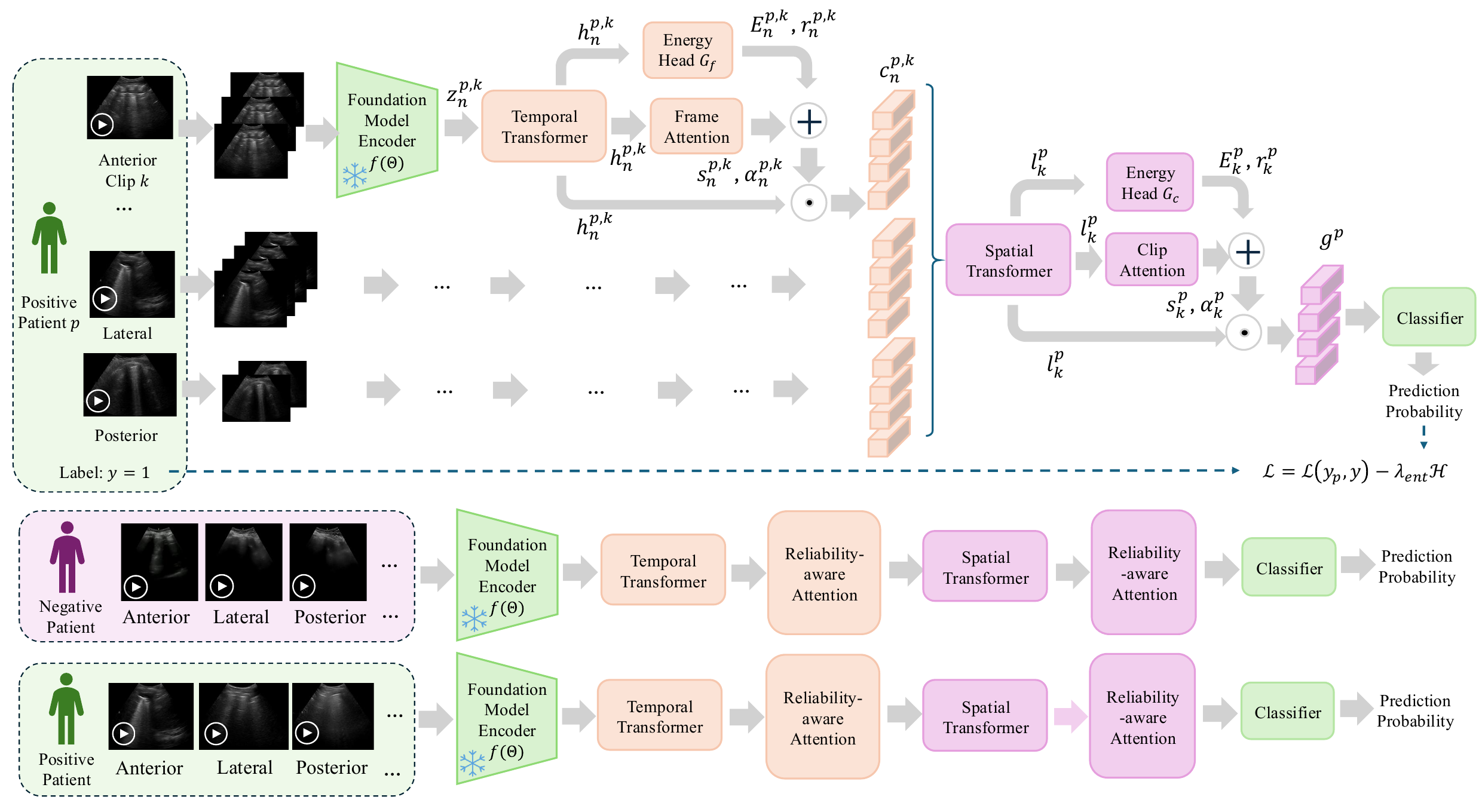} \\
	\caption{Overview of the Reliability-Aware Hierarchical Multiple Instance Learning (RA-HMIL) framework for weakly supervised patient-level lung ultrasound (LUS) diagnosis. Each patient contains a variable number of ultrasound clips, each with a variable number of frames. An ultrasound foundation model encodes individual frames into latent representations ($z_n^{p,k}$), which are further contextualized by a temporal Transformer to obtain ($h_n^{p,k}$). An energy head ($G_f$) generates energy-based reliability scores ($r_n^{p,k}$), which are combined with normalized attention weights ($\alpha_n^{p,k}$) to estimate clip-level representation ($c_n^{p,k}$). Reliability-aware attention then guides frame aggregation, while a spatial Transformer generates contextualized clip representations ($l_k^p$). Finally, clip-level reliability-aware attention aggregates informative clips into patient-level representations for diagnostic prediction.}
	\label{fig:model}
\end{figure*}

We propose a reliability-aware hierarchical multiple instance learning (RA-HMIL) framework for patient-level prediction from ultrasound sequences while explicitly modeling the hierarchical organization of the observations (Figure \ref{fig:model}). For each patient, multiple ultrasound clips may be acquired from different anatomical regions or views, with each clip consisting of multiple temporally ordered frames. Accordingly, RA-HMIL performs hierarchical representation learning and aggregation, progressively transforming frame-level pattern information into clip-level representations and then into a patient-level representation for final predictions.

The overall framework of RA-HMIL consists of four main stages. First, each ultrasound frame is processed by a pretrained ultrasound foundation model to obtain a latent frame representation. Second, a temporal Transformer models the temporal dependencies and correlations among frames within each ultrasound clip, producing temporally contextualized frame representations. These representations are subsequently aggregated using a reliability-aware frame-level attention mechanism to obtain a clip representation. Third, the resulting clip representations are processed by a spatial Transformer to model relationships among clips acquired from different anatomical regions of the same patient. The spatially contextualized clip representations are then aggregated using a reliability-aware clip-level attention mechanism to obtain a patient-level representation. Finally, a classification head maps the patient-level representation to the target prediction.

\subsection{Frame Representation Learning}
A latent representation $z^{p,k}_{n}$ is extracted from each ultrasound frame $\mathcal{F}^{p,k}_{n}$ using a pretrained ultrasound foundation model $f(\boldsymbol{\Theta})$ as the feature extractor:
\begin{align}
    z^{p,k}_{n} = f(\mathcal{F}^{p,k}_{n};\boldsymbol{\Theta}).
\end{align}
The extracted representation is further projected into a $D=256$-dimensional latent space $z^{p,k}_{n} \in \mathbb{R}^{D}$ using a linear projection $\{W_f,b_f\}$ followed by layer normalization (LN) and a GELU activation as
\begin{align}
    z^{p,k}_{n}=\operatorname{GELU}\bigg(\operatorname{LN}\left(W_f\cdot z^{p,k}_{n} + b_f\right)\bigg).
\end{align}

\subsection{Temporal Modeling Within Ultrasound Clips}
Frames within an ultrasound clip are temporally related observations of the same anatomical region. Therefore, rather than treating frame representations as independent instances, we employ a temporal Transformer to model temporal dependencies and correlations among frames. For a clip $k$ from the patient $p$, the sequence of frame representations is defined as $\big\{z^{p,k}_i|i\in\{1,...,N_k\}\big\}\in \mathbb{R}^{N_k \times D}$. First, learnable temporal positional embeddings $t^{p,k}$ associated with temporal position $i$ are added to the frame representations for generating frame representation with a temporal bias $\big\{\widetilde{z}^{p,k}_i|i\in\{1,...,N_k\}\big\}$ as
\begin{align}
    \widetilde{z}^{p,k}_i &= z^{p,k}_i+ t^{p,k}_i.
\end{align}
Therefore, the resulting frame sequence with temporal bias is processed by a temporal Transformer as
\begin{align}
    H^p_k &=\operatorname{TemporalTransformer}\left(\{\widetilde{z}^{p,k}_i\}\right), \\
    &= \big\{h^{p,k}_i|i\in\{1,...,n,...,N_k\}\big\}\in \mathbb{R}^{N_k \times D}.
\end{align}
A padding mask is applied to exclude nonexistent frames from the self-attention operation, allowing clips with different numbers of frames to be processed within the same batch.

\subsection{Energy-based Reliability-Aware Frame Aggregation}
In hierarchical ultrasound analysis, the quality and evidential strength of individual observations can vary substantially. Attention-based MIL estimates the relative importance of instances for a prediction task, but it does not explicitly characterize how strongly the learned representation of an instance supports a prediction. This distinction is relevant to ultrasound, where motion artifacts, acoustic shadowing, poor probe contact, signal degradation, and incomplete anatomical visualization can compromise feature quality. Such variability can also propagate through the hierarchy: weak frame representations may affect clip features, which in turn influence patient-level predictions.

To address this limitation, we introduce an energy-based reliability estimation mechanism at both frame and clip levels. Specifically, an energy score is computed for each instance representation and transformed into a differentiable reliability estimate. This estimate is incorporated into the corresponding attention computation to modulate the contribution of each instance during hierarchical aggregation. At the frame level, reliability-aware attention combines frame-level task relevance with representation reliability to aggregate individual frames into a clip-level representation. Similarly, at the clip level, the estimated reliability is integrated into attention-based aggregation to construct the final patient-level representation. Consequently, instances that are both diagnostically informative and reliably represented can contribute more strongly to higher-level features, whereas observations associated with weaker reliability estimates are attenuated. By jointly optimizing reliability estimation and attention-based aggregation with the patient-level prediction objective, the proposed mechanism enables end-to-end reliability-aware hierarchical representation learning.

\textbf{Energy-Based Frame Reliability Estimation.} After temporal contextualization, each frame representation from the $k$-th clip of the patient $p$ is represented by $h^{p,k}_n$. To explicitly characterize the reliability of these frame representations, a frame-level energy head $G_f(\cdot)$ is constructed by employing two linear layers with LN and GELU in between, and map each frame representation to a two-dimensional logit vector: 
\begin{align}
    x^{p,k}_n = G_f(h^{p,k}_n), \qquad \textrm{where } x^{p,k}_n\in\mathbb{R}^{2}. 
\end{align} 
Subsequently, the energy score for each frame representation is computed from the logit vector using the log-sum-exp energy function:
\begin{align} 
    E^{p,k}_n = -T_f \log \sum_i \exp \left( \frac{x^{p,k}_i}{T_f} \right), 
\end{align} 
where $T_f$ denotes the frame-level temperature parameter, and we set $T_f=1$. The resulting scalar energy provides a measure of the strength of the model evidence associated with the frame representation. Lower energy corresponds to stronger model evidence, whereas higher energy indicates weaker evidence and is therefore interpreted as lower representation reliability. Subsequently, the energy score is calculated as
\begin{align} 
    r^{p,k}_n = \exp \left( -\lambda_f (E_n^{p,k} - \bar{E}^{p,k}) \right),
\end{align} 
where $\bar{E}^{p,k}$ is the average energy score within the clip, and $\lambda_f>0$ controls the strength of the reliability term ($\lambda_f=1$). Importantly, the energy and reliability scores are computed directly during the forward pass rather than being estimated through a separate post-hoc procedure. Consequently, the reliability mechanism remains fully differentiable and can be optimized jointly with the hierarchical MIL model using the patient-level prediction objective.

\textbf{Reliability-Aware Frame Attention.} While the energy-based mechanism characterizes representation reliability, attention is used to estimate the task relevance of each frame by evaluating their importance. We employ gated attention to obtain the frame-level attention score from each temporally contextualized frame representation $h^{p,k}_n$: 
\begin{align} 
    s^{p,k}_n = w_f^{\top} \big[ \tanh \left(V_f \cdot h^{p,k}_n \right) \odot \sigma \left( U_f \cdot h^{p,k}_n \right) \big], 
\end{align} 
where $V_f$ and $U_f$ are learnable projection matrices, $w_f$ is a learnable attention vector, and $\odot$ denotes element-wise multiplication. The attention score reflects how informative a frame is for the prediction task but does not explicitly account for the reliability of its representation. 

Therefore, we combine task relevance and representation reliability by incorporating the logarithm of the reliability score into the attention score. The logarithmic formulation provides a principled way to integrate reliability with the attention score in the attention-logit space. Because the final attention weights are obtained through a softmax operation, adding a logarithmic reliability term is equivalent to modulating the attention weights via multiplication by a reliability factor. Specifically, the reliability-aware attention scores $\widetilde{s}^{p,k}_i$ are calculated as
\begin{align} 
    \widetilde{s}^{p,k}_n = s^{p,k}_n + \log r^{p,k}_n
\end{align} 
Subsequently, the resulting reliability-aware attention scores are normalized across the valid frames within each clip using a masked softmax as 
\begin{align} 
    \alpha^{p,k}_i = \frac{ \exp \left(\widetilde{s}^{p,k}_i\right) }{ \displaystyle \sum_{j\in\mathcal{F}^{p,k}} \exp \left(\widetilde{s}^{p,k}_j \right) } 
\end{align} 
where $\mathcal{F}^{p,k}$ denotes the set of valid frames from the clip $k$ of the patient $p$. The clip-level representation is subsequently obtained by weighted aggregation of the temporally contextualized frame representations as
\begin{align} 
    c^p_k = \sum_{i\in\mathcal{F}^{p,k}} \alpha^{p,k}_i h^{p,k}_i.
\end{align} 
This formulation allows the model to distinguish between two complementary properties of each frame: \emph{task relevance} and \emph{representation reliability}. Thus, frames that are both task-relevant and reliable are preferentially retained during aggregation, whereas frames with weak model evidence are down-weighted even when they have high information level.

\subsection{Spatial Modeling Across Ultrasound Clips}
A patient-level LUS examination may comprise multiple video clips acquired from different anatomical regions or imaging views. These clips can provide complementary or redundant diagnostic information, and their interpretation may depend on findings from other regions of the same patient. However, conventional MIL typically treats each clip as an independent instance during feature aggregation, potentially overlooking contextual relationships among anatomically related observations. To address this limitation, we introduce a spatial Transformer to model interactions among clip-level representations before patient-level aggregation. Specifically, the Transformer captures contextual dependencies across clips, allowing the representation of each clip to be informed by other observations within the same examination. This enables the model to integrate complementary findings, account for redundant information, and capture distributed evidence of pulmonary abnormalities across different anatomical regions. By explicitly modeling cross-clip relationships, the proposed approach constructs a more comprehensive patient-level representation of heterogeneous LUS examinations. The resulting clip representations are organized as $\big\{c^p_i|i\in \{1,...,K_p\}\big\} \in \mathbb{R}^{K_p\times D}$. Subsequently, learnable anatomical/spatial positional embeddings $a^p$ associated with spatial position $i$ are added to each clip representations for generating clip representation with spatial bias $\big\{\widetilde{c}^p_i|i\in\{1,...,K_p\}\big\}$ as
\begin{align}
    \widetilde{c}^p_i=c^p_i+a^p_i,
\end{align}
Subsequently, the resulting clip sequence with position bias is processed by using a spatial Transformer as
\begin{align}
    L^p &=\operatorname{SpatialTransformer}\left(\{\widetilde{c}^p_i\}\right), \\
    &=\big\{l^p_i|i\in\{1,...,k.,...,K_p\}\big\}\in \mathbb{R}^{K_p \times D}.
\end{align}
A clip-level padding mask is applied so that nonexistent clips do not contribute to the self-attention operation. This enables the model to accommodate patients with different numbers of ultrasound clips.

\subsection{Energy-Based Reliability-Aware Clip Aggregation}
Although frame-level reliability guides the formation of clip representations, the reliability of a clip also depends on factors that are not fully captured at the frame level, including anatomical coverage, visualization quality, and the diagnostic ambiguity of the overall view. We therefore introduce a separate clip-level energy head to estimate the evidential strength of each spatially contextualized clip representation and incorporate this estimate into clip-level attention. This allows patient-level aggregation to account for reliability at the clip level rather than assuming that it is directly inherited from the constituent frames.

\textbf{Energy-Based Clip Reliability Estimation.} After spatial contextualization, each clip representation from the patient $p$ is represented as $l^p_k$. For each spatially contextualized clip representation, a second clip-level energy head $G_c(\cdot)$ with the identical architecture is employed to produce a logit vector:
\begin{align}
    x^p_k=G_c(l^p_k), \qquad \textrm{where } x^p_k\in\mathbb{R}^{2}.
\end{align}
Subsequently, the energy score for each clip representation is computed using the same energy function as
\begin{align}
    E^p_k=-T_c\log\sum_i\exp\left(\frac{x^p_i}{T_c}\right),
\end{align}
where $T_c$ denotes the clip-level temperature parameter, and we set $T_c=1$. As at the frame level, a clip-level reliability score is transformed as
\begin{align} 
    r^p_k = \exp \left( -\lambda_c (E^p_k - \bar{E}^p_k) \right),
\end{align} 
where $\bar{E}^p_k$ is the average energy score within the patient, and $\lambda_c>0$ controls the strength of the reliability term ($\lambda_c=1$). The two energy branches operate at different levels of the hierarchical representation. The frame-level energy characterizes the reliability of individual observations within a clip, whereas the clip-level energy evaluates the reliability of the resulting clip representation after temporal and spatial contextualization. This distinction allows the model to account for reliability both at the level of individual ultrasound observations and at the level of the higher-order anatomical information represented by each clip.

\textbf{Reliability-Aware Clip Attention.} The spatially contextualized clip representations are aggregated using a second gated attention to obtain clip-level attention score from each spatially contextualized clip representation $l^p_k$:
\begin{align}
    s^p_k=w_c^{\top}\big[\tanh\left(V_c\cdot l^p_k\right)\odot\sigma\left(U_c\cdot l^p_k\right)\big].
\end{align}
where $V_c$ and $U_c$ are learnable projection matrices and $w_c$ is a learnable attention vector. Similarly to the frame-level aggregation, we incorporate the clip reliability into the attention logit as
\begin{align}
    \widetilde{s}^p_k=s^p_k+\log r^p_k
\end{align}
Subsequently, the normalized clip attention weights are computed over the valid clips for patient $p$:
\begin{align}
    \alpha^p_k=\frac{\exp\left(\widetilde{s}^p_k\right)}{\displaystyle\sum_{j\in\mathcal{C}_p}\exp\left(\widetilde{s}^p_j\right)}
\end{align}
where $\mathcal{C}^p$ denotes the set of valid clips for patient $p$. The final patient-level representation is obtained by weighting aggregation of the spatially contextualized clip representations as
\begin{align}
  g^p=\sum_{i\in\mathcal{C}^p}\alpha^p_i l^p_i.
\end{align}
Overall, the proposed hierarchical aggregation mechanism enables reliability to be considered progressively across the representation hierarchy. Frame-level reliability determines which observations contribute to the formation of each clip representation, while clip-level reliability determines which spatially contextualized clips contribute to the patient representation. The resulting framework therefore distinguishes not only which observations are relevant to the prediction task, but also whether the evidence supporting those observations is sufficiently reliable to influence higher-level representations.

\textbf{Interpretation of Relevance and Reliability.} The frame- and clip-level attention weights indicate the relative contribution of observations to the patient-level prediction, whereas the corresponding energy-based reliability estimates characterize the evidential strength of their representations. Examining these outputs together provides complementary information about which observations influence a prediction and how reliably they are represented.

\subsection{Patient-level Prediction}
Finally, the patient-level prediction logit is obtained from the patient-level representation using a linear classification head as
\begin{align}
    \hat{y}_p=W_p\cdot g^p+b_p.
\end{align}

\subsection{Training Objective with Attention Entropy Regularization}
The RA-HMIL framework is optimized end-to-end using a patient-level binary classification objective via a weakly supervised training. Given the patient-level logit $y_p$ and ground-truth label $y\in\{0,1\}$, we employ a weighted binary cross-entropy loss with logits $\mathcal{L}(y_p,y)$ to mitigate class imbalance via a positive-class weight compensates. Because the proposed reliability mechanism is differentiable, gradients from the patient-level classification objective propagate through the whole framework. Consequently, the energy heads and reliability-aware aggregation mechanisms are optimized jointly with the downstream classification task rather than requiring a separate reliability estimation stage.

To optionally control the concentration of the frame-level attention distribution, an attention entropy regularization term is incorporated into the training objective. For a clip containing $N_k$ valid frames, its frame-level attention entropy is defined as
\begin{align}
    \mathcal{H}^p_k=-\sum_{n\in\mathcal{F}^{p,k}}\alpha^{p,k}_n\log\left(\alpha^{p,k}_n+\epsilon\right),
\end{align}
The average attention entropy across the valid clips $k$ among patients $p$ is then incorporated into the training objective as
\begin{align}
    \mathcal{L}=\mathcal{L}(\hat{y}_p,y)-\lambda_{\mathrm{ent}}\mathcal{H},
\end{align}
where $\lambda_{\mathrm{ent}}>0$ controls the strength of the entropy regularization, and we set $\lambda_{\mathrm{ent}}=0.01$. The negative sign reflects the fact that minimizing $\mathcal{L}$ while subtracting the entropy term encourages higher attention entropy and consequently discourages excessively concentrated attention distributions.

\textbf{Instance Dropout for Variable-Length Ultrasound Examinations.} To improve robustness to variations in the number and composition of acquired ultrasound observations, we introduce MIL-specific instance dropout during training. Unlike conventional feature dropout, which randomly suppresses individual feature elements, instance dropout simulates incomplete data acquisition by temporarily removing entire frames or clips from the aggregation process through stochastic mask modification. Specifically, given an instance with binary validity mask $m_i\in\{0,1\}$, the dropout-modified mask is defined as
\begin{align}
    \widetilde{m}_i = m_i\mathbb{1}(u_i>p_d),\qquad u_i\sim\mathcal{U}(0,1),
\end{align}
where $p_d$ denotes the instance-dropout probability, and $\mathbb{1}(\cdot)$ is the indicator function. Originally invalid instances remain excluded, while valid instances are retained with probability $1-p_d$. The operation can be applied independently to frame-level and clip-level instances. To prevent empty bags, the original mask is restored whenever dropout would remove all valid instances within a clip or patient. Instance dropout is applied only during training and never during validation or testing. In all reported experiments, instance dropout was set to $p = 0.1$ at both the frame and clip levels.

\section{Experiments}
\subsection{Datasets}
We evaluated RA-HMIL on two publicly available LUS datasets, the COVID Bluepoint Lung Ultrasound (COVID-BLUeS) dataset \cite{wiedemann2025covid} and the OpenPOCUS dataset \cite{kumar2026creation}. Both contain videos acquired from multiple lung regions, providing a patient-level collection of spatially distributed, temporally varying observations. In both tasks, a patient is a bag, each clip is an instance at the clip level, each frame is an instance at the frame level, and the label is binary at the patient level ($1 = positive$, $0 = negative$). No clip- or frame-level labels are used.

\textbf{Task 1: COVID-19 detection (COVID-BLUeS).} The dataset was collected prospectively at Maastricht University Medical Centre between February and May 2021 from patients suspected of COVID-19. Lung ultrasound examinations were performed following the Bedside Lung Ultrasound in Emergency (BLUE) protocol, with recordings obtained from six anatomical locations corresponding to the anterior, lateral, and posterior regions of both lungs. After quality-control exclusions, the dataset includes 63 patients with 362 clips. A patient is labeled positive ($n = 33$) if PCR testing confirmed COVID-19, and negative ($n = 30$) otherwise.

\textbf{Task 2: Abnormal versus healthy lung classification (OpenPOCUS).} This open-access repository was derived from a multicenter prospective cohort study conducted between March 2020 and April 2022. It contains 226 adult patients with respiratory symptoms and healthy controls, with 1,871 clips from multiple ultrasound devices, acquired with a standardized 12-zone protocol or a modified 8-zone protocol when a complete examination was not feasible. Diagnoses include COVID-19 pneumonia, bacterial and non-COVID viral pneumonia, obstructive airway disease, and pulmonary edema. A patient is labeled positive ($n = 143$) if diagnosed with any pulmonary abnormality and negative ($n = 83$) otherwise. The positive class therefore pools several etiologies, and the task is abnormality detection rather than etiological differentiation.

\subsection{Implementation details}
The proposed RA-HMIL model was implemented in PyTorch and trained on an NVIDIA RTX A6000 GPU with a batch size of 4. We employed URFM, a pre-trained ultrasound foundation model, as the frame feature extractor \cite{kang2025urfm}, and was kept frozen during network training. URFM utilized ViT as the backbone, and URFM (ViT-Base) was employed for experimental evaluation. The framework was optimized using AdamW with an initial learning rate of $1\times10^{-4}$ and a cosine annealing schedule with a minimum learning rate of $1\times10^{-5}$. Training was performed for 200 epochs, with global gradient norm clipping at 1.0 to improve optimization stability.

LUS video clips were independently preprocessed before model training. For each clip, the ultrasound imaging sector was detected in five uniformly sampled frames, and the median bounding box was used as a fixed region of interest (ROI) across all frames to minimize cropping fluctuations. If detection failed, the original full frame was retained. Frames were converted to grayscale, denoised using bilateral filtering, enhanced with contrast-limited adaptive histogram equalization, and resized to $224\times224$ pixels. Intensities were normalized using dataset-specific statistics, and each image was replicated across three channels to produce a $3\times224\times224$ input. Frames were decoded sequentially and sampled using a fixed temporal stride, followed by uniform subsampling when a clip exceeded the maximum frame limit. No temporal padding or frame repetition was applied, preserving variable-length sequences. Each patient retained multiple independently processed clips, with a separate ROI for each clip.

To preserve temporal consistency, spatial augmentations were applied using the same randomly sampled parameters across all frames within each clip. These included horizontal flipping (probability 0.5) and affine transformations with rotations of $\pm10^\circ$, translations of up to $5\%$ of the image dimensions, and isotropic scaling between 0.9 and 1.1, using bilinear interpolation. Intensity augmentations included additive brightness shifts of $\pm0.1$, multiplicative contrast scaling within $\pm10\%$, and additive zero-mean Gaussian noise ($\sigma=0.03$), independently sampled for each image element. Random spatial erasing was applied with a probability of 0.2, using a shared spatial region across the clip that covered $2-10\%$ of the image area with aspect ratios between 0.3 and 3.3. Erased regions were filled with zero, corresponding to the normalized mean intensity.

Model performance was evaluated using the area under the receiver operating characteristic curve (AUC), accuracy, sensitivity, specificity, and F1 score. AUC was used as the primary evaluation metric because it assesses discriminative performance across classification thresholds, while the remaining metrics characterize complementary aspects of classification performance. Five-fold cross-validation was conducted independently for patient-level splits within each dataset, with the experiments repeated using two different random seeds (0 and 42) to assess the stability of model performance. 

\subsection{Comparison with MIL methods}
To evaluate the effectiveness of RA-HMIL for patient-level LUS diagnosis, we compared it with seven representative multiple instance learning (MIL) methods: Mean-Pooling MIL, Max-Pooling MIL, Attention-Based MIL (ABMIL) \cite{ilse2018attention}, Gated-Attention MIL \cite{ilse2018attention}, TransMIL \cite{shao2021transmil}, DTFD-MIL \cite{zhang2022dtfd}, and AttriMIL \cite{cai2025attrimil}. These methods encompass diverse instance aggregation strategies, including conventional pooling, attention-based weighting, transformer-based contextual modeling, and feature distillation, providing a comprehensive benchmark for evaluating the proposed reliability-aware hierarchical aggregation framework.

On the COVID-BLUeS dataset, RA-HMIL achieved the best overall performance, outperforming the competing methods in AUC, accuracy, sensitivity, and F1 score (Table~\ref{tab1}). In particular, RA-HMIL achieved an AUC of $89.80\%$, improving upon the second-best method, TransMIL ($85.56\%$), by $4.24$ percentage points. This substantial improvement demonstrates the effectiveness of RA-HMIL in distinguishing between patient-level diagnostic categories. Notably, RA-HMIL also achieved the highest sensitivity and F1 score, suggesting its improved ability to identify positive cases while maintaining a favorable balance between precision and recall. Although its specificity was slightly lower than that of some competing methods, RA-HMIL maintained competitive performance in this metric.

Similar improvements were observed on the OpenPOCUS dataset (Table~\ref{tab2}), where RA-HMIL consistently outperformed all competing methods across the five evaluation metrics. Specifically, it achieved an AUC of $88.84\%$, representing a 7.47-percentage-point improvement over the second-best method, TransMIL ($81.37\%$). The substantial AUC improvement further demonstrates the discriminative capability and robustness of the proposed framework across different LUS datasets. In addition to its superior AUC, RA-HMIL achieved the highest accuracy, specificity, sensitivity, and F1 score, indicating more balanced classification performance. Taken together, the consistent improvements across both datasets demonstrate the advantages of RA-HMIL over conventional pooling-, attention-, and transformer-based MIL approaches. These findings support the effectiveness of reliability-aware hierarchical aggregation in capturing complementary diagnostic information from heterogeneous LUS examinations and improving patient-level diagnosis.

\begin{table*}[!t]
\centering
\caption{Performance comparison of RA-HMIL with representative state-of-the-art multiple instance learning (MIL) methods on the COVID-BLUeS dataset. Performance is reported as mean $\pm$ standard deviation across repeated experiments for AUC, accuracy, specificity, sensitivity, and F1 score. The best performance for each metric is highlighted in \textbf{bold}.}
\label{tab1}
\resizebox{\textwidth}{!}{
\begin{tabular}{c|cccccc}
\toprule
MIL Methods & AUC & Accuracy & Specificity & Sensitivity & F1 score \\
\midrule
Mean-pooling MIL    & 77.07$\pm$0.28 & 71.43$\pm$0.00 & 81.67$\pm$2.36 & 62.12$\pm$2.14  & 69.48$\pm$0.73  \\
Max-pooling MIL     & 79.85$\pm$1.79 & 73.02$\pm$6.73 & 80.00$\pm$0.00 & 66.67$\pm$12.86 & 71.82$\pm$8.91 \\
ABMIL               & 81.46$\pm$0.21 & 75.90$\pm$0.41 & 80.73$\pm$0.54 & 71.52$\pm$0.28  & 75.67$\pm$0.37  \\
Gated-attention MIL & 82.68$\pm$0.07 & 75.40$\pm$1.12 & 80.00$\pm$0.00 & 71.21$\pm$2.14  & 75.19$\pm$1.41 \\
TransMIL            & 85.56$\pm$2.14 & 74.60$\pm$4.49 & 86.67$\pm$9.43 & 63.64$\pm$17.14 & 71.75$\pm$9.01 \\
DTFD-MIL            & 82.07$\pm$0.36 & 76.19$\pm$2.24 & 83.33$\pm$0.00 & 69.70$\pm$4.29  & 75.38$\pm$2.89 \\
AttriMIL            & 80.53$\pm$2.82 & 69.84$\pm$2.24 & \textbf{86.67}$\pm$4.71 & 54.55$\pm$0.00  & 65.48$\pm$1.68 \\
\midrule
RA-HMIL             & \textbf{89.80}$\pm$0.43 & \textbf{81.75}$\pm$1.12 & 81.67$\pm$7.07 & \textbf{81.82}$\pm$8.57 & \textbf{82.35}$\pm$2.41 \\
\bottomrule 
\end{tabular}}
\end{table*}

\begin{table*}[!t]
\centering
\caption{Performance comparison of RA-HMIL with representative state-of-the-art multiple instance learning (MIL) methods on the OpenPOCUS dataset. Performance is reported as mean $\pm$ standard deviation across repeated experiments for AUC, accuracy, specificity, sensitivity, and F1 score. The best performance for each metric is highlighted in \textbf{bold}.}
\label{tab2}
\resizebox{\textwidth}{!}{
\begin{tabular}{c|cccccc}
\toprule
MIL Methods & AUC & Accuracy & Specificity & Sensitivity & F1 score \\
\midrule
Mean-pooling MIL    & 76.47$\pm$0.01 & 70.75$\pm$1.31 & 64.74$\pm$2.15 & 74.31$\pm$0.73 & 76.17$\pm$1.15 \\
Max-pooling MIL     & 76.74$\pm$0.10 & 71.68$\pm$0.63 & 58.43$\pm$4.26 & 79.37$\pm$1.48 & 78.01$\pm$0.06 \\
ABMIL               & 77.92$\pm$0.44 & 73.45$\pm$1.25 & 60.84$\pm$0.85 & 80.77$\pm$2.47 & 79.37$\pm$1.27 \\
Gated-attention MIL & 79.61$\pm$0.18 & 71.90$\pm$0.31 & 66.87$\pm$5.96 & 74.83$\pm$3.96 & 77.10$\pm$1.13 \\
TransMIL            & 81.37$\pm$0.48 & 75.44$\pm$0.94 & 63.86$\pm$5.11 & 82.17$\pm$1.48 & 80.90$\pm$0.31 \\
DTFD-MIL            & 79.68$\pm$0.57 & 74.34$\pm$1.25 & 59.04$\pm$1.70 & 83.22$\pm$2.97 & 80.39$\pm$1.33 \\
AttriMIL            & 77.18$\pm$0.46 & 72.79$\pm$0.31 & 66.87$\pm$9.37 & 76.22$\pm$5.93 & 77.95$\pm$1.54 \\
\midrule
RA-HMIL             & \textbf{88.84}$\pm$0.83 & \textbf{85.84}$\pm$0.63 & \textbf{81.33}$\pm$0.85 & \textbf{88.46}$\pm$0.49 & \textbf{88.77}$\pm$0.50 \\
\bottomrule 
\end{tabular}}
\end{table*}

\subsection{Effect of the frame feature extractor}
To investigate the impact of feature representations on RA-HMIL and evaluate the benefits of ultrasound-specific foundation models, we compared URFM-Base with three commonly used pretrained feature extractors: ResNet18 \cite{he2016deep}, EfficientNet \cite{tan2019efficientnet}, and ConvNeXt \cite{liu2022convnet}. All feature extractors were integrated into the same RA-HMIL framework to ensure a consistent comparison.

On the COVID-BLUeS dataset, URFM-Base achieved the best overall performance, yielding the highest AUC, accuracy, and F1 score among the evaluated feature extractors (Table~\ref{tab3}). In particular, it achieved an AUC of $89.80\%$, outperforming the strongest conventional backbone, ConvNeXt-Tiny ($86.03\%$). ResNet18 also demonstrated competitive performance, particularly in sensitivity, while maintaining a relatively balanced classification profile. In contrast, EfficientNet achieved the highest sensitivity but substantially lower specificity, indicating a tendency toward positive predictions. Conversely, ConvNeXt-Tiny achieved the highest specificity but considerably lower sensitivity, suggesting reduced effectiveness in identifying positive cases.

Similar findings were observed on the OpenPOCUS dataset (Table~\ref{tab4}), where URFM-Base consistently outperformed all conventional feature extractors in AUC, accuracy, specificity, and F1 score. Notably, it achieved an AUC of $88.84\%$, compared with $85.65\%$ for the second-best backbone, ConvNeXt-Tiny. Although ConvNeXt-Tiny achieved the highest sensitivity, its substantially lower specificity indicates a less balanced classification performance. ResNet18 and EfficientNet also exhibited competitive sensitivity but did not achieve comparable overall discrimination performance. These results further demonstrate the advantage of URFM-Base in providing discriminative feature representations across different LUS datasets.

\begin{table*}[!t]
\centering
\caption{Performance comparison of RA-HMIL using different feature extractors on the COVID-BLUeS dataset. Performance was evaluated AUC, accuracy, specificity, sensitivity, and F1 score, and demonstrated as mean$\pm$standard deviation. \textbf{Bold} represents the best performance.}
\label{tab3}
\resizebox{\textwidth}{!}{
\begin{tabular}{c|cccccc}
\toprule
Feature Extractors & AUC & Accuracy & Specificity & Sensitivity & F1 score \\
\midrule
ResNet18        & 85.37$\pm$0.71 & 79.37$\pm$4.49 & 71.67$\pm$11.79 & 86.36$\pm$2.14 & 81.52$\pm$2.92 \\
EfficientNet    & 83.79$\pm$4.79 & 57.14$\pm$2.24 & 11.67$\pm$2.36 & \textbf{98.48}$\pm$2.14 & 70.65$\pm$1.54 \\
ConvNeXt (Tiny) & 86.03$\pm$3.25 & 70.63$\pm$3.37 & \textbf{98.33}$\pm$2.36 & 45.45$\pm$8.57 & 61.60$\pm$7.17 \\
URFM (Base)     & \textbf{89.80}$\pm$0.43 & \textbf{81.75}$\pm$1.12 & 81.67$\pm$7.07 & 81.82$\pm$8.57 & \textbf{82.35}$\pm$2.41 \\
\bottomrule 
\end{tabular}}
\end{table*}

\begin{table*}[!t]
\centering
\caption{Performance comparison of RA-HMIL using different feature extractors on the OpenPOCUS dataset. Performance was evaluated AUC, accuracy, specificity, sensitivity, and F1 score, and demonstrated as mean$\pm$standard deviation. \textbf{Bold} represents the best performance.}
\label{tab4}
\resizebox{\textwidth}{!}{
\begin{tabular}{c|cccccc}
\toprule
Feature Extractors & AUC & Accuracy & Specificity & Sensitivity & F1 score \\
\midrule
ResNet18        & 83.55$\pm$1.72 & 77.88$\pm$0.63 & 57.23$\pm$5.96 & 89.86$\pm$2.47 & 83.71$\pm$0.01 \\
EfficientNet    & 81.31$\pm$0.07 & 77.43$\pm$0.00 & 62.05$\pm$4.26 & 86.36$\pm$2.47 & 82.88$\pm$0.41 \\
ConvNeXt (Tiny) & 85.65$\pm$0.77 & 80.53$\pm$1.25 & 50.60$\pm$5.11 & \textbf{97.90}$\pm$0.99 & 86.43$\pm$0.64 \\
URFM (Base)     & \textbf{88.84}$\pm$0.83 & \textbf{85.84}$\pm$0.63 & \textbf{81.33}$\pm$0.85  & 88.46$\pm$0.49 & \textbf{88.77}$\pm$0.50 \\
\bottomrule 
\end{tabular}}
\end{table*}

\subsection{Analysis on Frame-level Reliability}
To further investigate the behavior of the proposed reliability-aware attention mechanism, we selected representative frames from eight test patients, including examples with relatively low and high reliability scores.

\begin{figure*}[!ht]
	\centering
	\includegraphics[width=\linewidth]{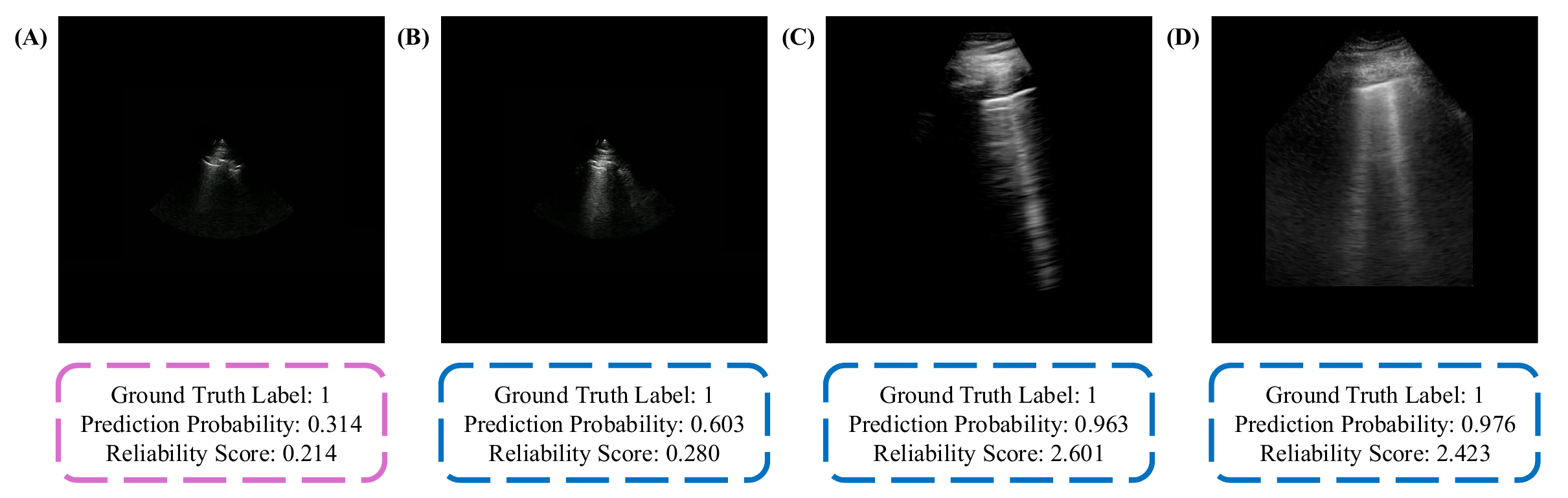} \\
	\caption{Representative lung ultrasound frames illustrating frame-level reliability scores and patient-level prediction probabilities on the OpenPOCUS dataset. (A, B) Poorly visualized frames receive low reliability scores (0.214 and 0.280), corresponding to an incorrect and a low-confidence correct patient-level prediction, respectively. (C, D) Frames with clearer pleural visualization and prominent vertical artifacts receive higher reliability scores (2.601 and 2.423) and correspond to confident, correct predictions.}
	\label{fig:reliability1}
\end{figure*}

\begin{figure*}[!ht]
	\centering
	\includegraphics[width=\linewidth]{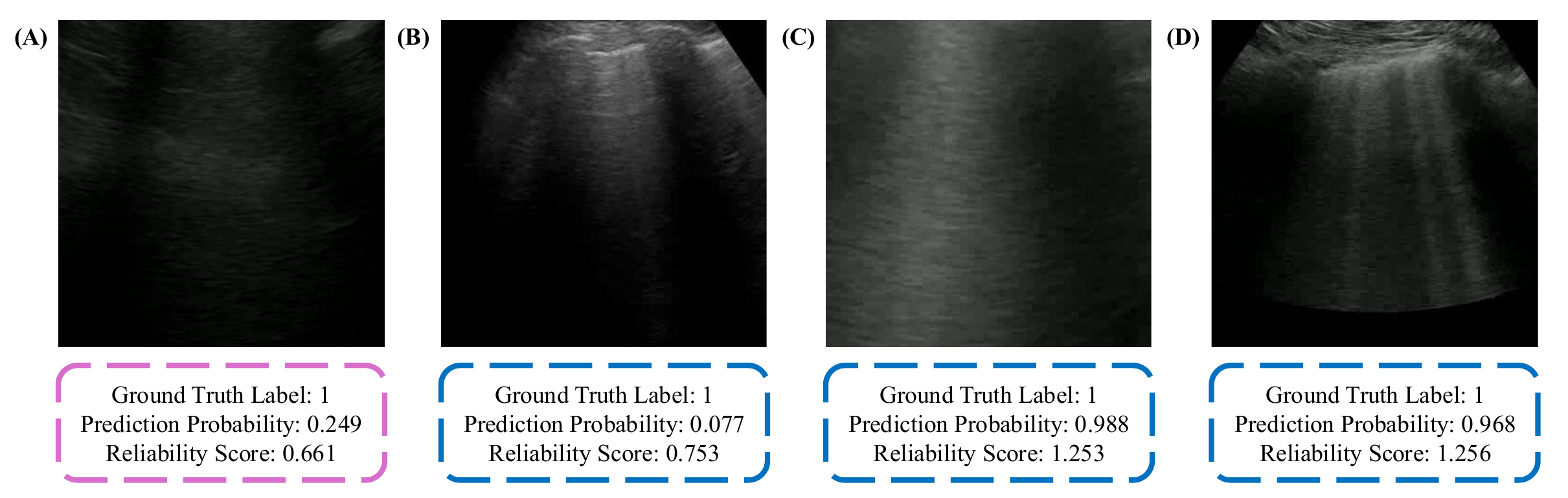} \\
	\caption{Representative lung ultrasound frames illustrating frame-level reliability scores and corresponding patient-level prediction probabilities on the COVID-BLUeS dataset. (A, B) Poorly visualized frames with limited anatomical detail receive relatively low reliability scores (0.661 and 0.753), corresponding to incorrect patient-level predictions. (C, D) Frames with more discernible pleural interfaces and prominent vertical artifacts receive higher reliability scores (1.253 and 1.256), corresponding to confident and correct patient-level predictions.}
	\label{fig:reliability2}
\end{figure*}

In Figure~\ref{fig:reliability1}, frames A and B exhibit poor visualization quality, characterized by a restricted field of view, limited anatomical detail, and poorly discernible pleural and underlying lung structures. These frames receive low reliability scores of 0.214 and 0.280, respectively. Their corresponding patient-level prediction probabilities are 0.314 and 0.603. Given that both patients have positive ground-truth labels, patient A is incorrectly classified as negative, whereas patient B is correctly classified but with relatively low confidence. Similarly, in Figure~\ref{fig:reliability2}, frames A and B exhibit limited anatomical visualization, with poorly defined pleural interfaces and reduced visibility of underlying lung structures. Although frame B shows a partially discernible pleural interface, the overall image quality remains limited. These frames receive reliability scores of 0.661 and 0.753, respectively, and are associated with prediction probabilities of 0.249 and 0.077. Both patients are incorrectly classified as negative despite having positive ground-truth labels.

In contrast, frames C and D in Figure~\ref{fig:reliability1} exhibit clearer anatomical visualization, with more discernible pleural interfaces and prominent vertical hyperechoic artifacts extending into the underlying lung regions. They receive substantially higher reliability scores of 2.601 and 2.423, respectively, with corresponding patient-level prediction probabilities of 0.963 and 0.976. A similar pattern is observed in Figure~\ref{fig:reliability2}, where frames C and D receive higher reliability scores of 1.253 and 1.256, respectively. Frame D exhibits a relatively well-defined pleural interface and prominent vertical artifacts, whereas frame C shows more diffuse but relatively uniform parenchymal visualization. Their corresponding prediction probabilities are 0.988 and 0.968, indicating confident and correct positive predictions. Collectively, these examples illustrate that frames with more informative visual features tend to receive higher reliability estimates and are associated with more confident patient-level predictions.

Overall, these representative cases illustrate the complementary roles of attention and reliability in the proposed multiple instance learning (MIL) framework. While attention captures the task relevance of individual frames, reliability provides an additional estimate of the quality and trustworthiness of their visual information. Through the reliability modulation, frames with lower reliability receive reduced attention weights during aggregation, thereby limiting the influence of potentially uninformative observations on the resulting patient-level representations. Incorporating reliability into attention aggregation thus provides a mechanism for suppressing poorly visualized observations while emphasizing more reliable and informative frames. Nevertheless, these qualitative examples demonstrate an association between frame-level reliability and patient-level prediction behavior rather than establishing a causal relationship between reliability weighting and diagnostic performance.

\subsection{Clip-level and Patient-level Reliability Analysis}
\begin{figure*}[!t]
    \centering
    \begin{subfigure}
        \centering
        \includegraphics[width=0.9\linewidth]{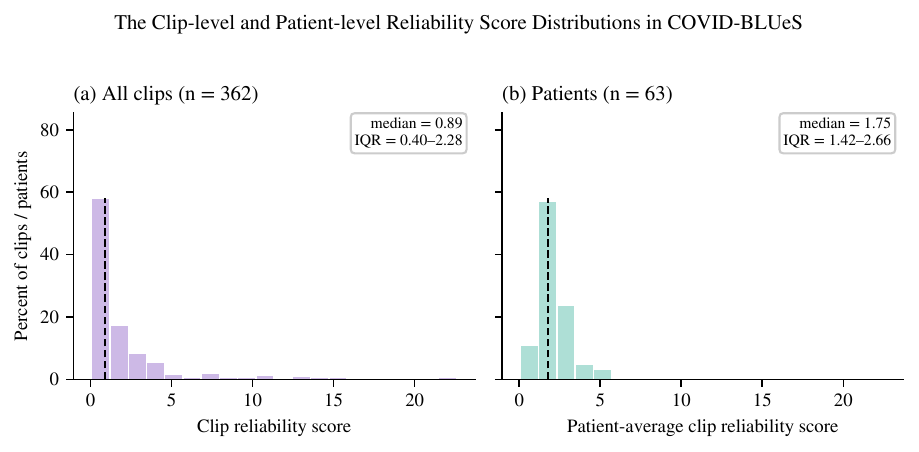}
    \end{subfigure}

    \begin{subfigure}
        \centering
        \includegraphics[width=0.9\linewidth]{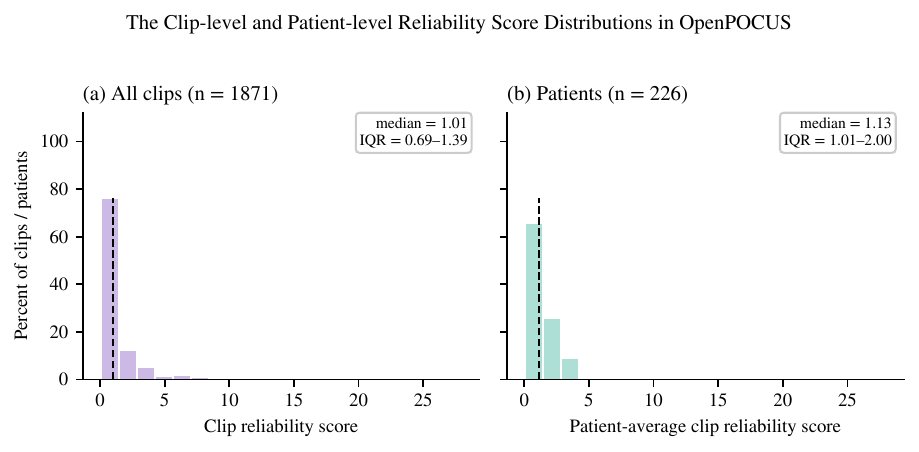}
    \end{subfigure}
    \caption{The histogram distributions of clip-level and patient-level reliability scores in the COVID-BLUeS and OpenPOCUS datasets.}
    \label{fig:hist}
\end{figure*}

The distributions of clip-level and patient-level reliability scores are shown across the COVID-BLUeS and OpenPOCUS datasets (Figure \ref{fig:hist}). Both datasets show right-skewed distributions, with most clips and patients concentrated at relatively low reliability scores and a small proportion exhibiting higher scores. In COVID-BLUeS (n = 362 clips; 63 patients), the median clip-level reliability score was 0.89 (IQR: 0.40–2.28), while the median patient-average reliability score was 1.75 (IQR: 1.42–2.66). In OpenPOCUS (n = 1,871 clips; 226 patients), the corresponding median scores were 1.01 (IQR: 0.69–1.39) and 1.13 (IQR: 1.01–2.00), respectively. These distributions demonstrate variability in reliability across both individual clips and patients, highlighting the potential of the proposed reliability estimation approach to characterize differences in ultrasound data quality.

\section{Discussion}
\textbf{Principal findings.} This study evaluated RA-HMIL for patient-level LUS classification using two public datasets that differed in diagnostic task, patient cohort, acquisition protocols, and ultrasound devices. RA-HMIL achieved the highest AUC among the compared MIL methods on both COVID-BLUeS ($89.80\%$) and OpenPOCUS ($88.84\%$), together with higher sensitivity and F1 scores. These findings support the potential benefit of explicitly modeling the hierarchical structure of LUS examinations, in which temporally ordered frames form clips and clips acquired from different anatomical regions constitute a patient-level examination. This structured representation may provide advantages over pooling-, attention-, and transformer-based MIL approaches that treat instances as a flat collection. In addition, RA-HMIL incorporates energy-based reliability estimates to adjust the contributions of individual frames and clips according to their relative model evidence, potentially reducing the influence of observations with weak evidence, such as poorly visualized or partially acquired scans. However, because the current experiments do not independently isolate the effects of hierarchical modeling and reliability weighting, the contribution of each component to the observed performance remains to be established. Furthermore, as training and evaluation were conducted independently within each dataset, the results demonstrate performance across two distinct settings rather than cross-dataset generalizability.

\textbf{Effect of ultrasound-specific features.} The backbone comparison (Tables \ref{tab3} and \ref{tab4}) highlights the potential value of ultrasound-specific representations for patient-level LUS classification. URFM-Base achieved higher AUCs than ResNet18, EfficientNet, and ConvNeXt-Tiny on both datasets, while maintaining a more balanced sensitivity-specificity profile. One possible explanation is that ultrasound-specific pretraining provides representations better suited to capturing sonographic patterns, including B-lines, pleural-line abnormalities, and consolidations, which may not be optimally represented by features learned primarily from natural images. Nevertheless, the compared backbones differ not only in pretraining domain but also in architecture and model capacity; therefore, the observed advantage cannot be attributed exclusively to ultrasound-specific pretraining. Further controlled comparisons and external validation are needed to clarify the contribution of pretraining and assess the generalizability of these representations across clinical settings.

\textbf{Reliability estimates and interpretability.} The qualitative analyses (Figures \ref{fig:reliability1}-\ref{fig:hist}) provide preliminary insight into the behavior of the proposed reliability mechanism. Frames with clearer pleural visualization and prominent vertical artifacts generally received higher reliability scores and were associated with more confident, correct patient-level predictions. Conversely, poorly visualized frames tended to receive lower scores and were more frequently associated with incorrect or less confident predictions. Variations in frame- and clip-level reliability scores across both datasets further suggest that the estimates reflect differences in the model's relative assessment of individual observations. However, these findings are based on representative qualitative examples and should not be interpreted as evidence of a causal relationship between reliability weighting and classification performance. Importantly, reliability scores are computed relative to other instances within the same clip or patient and therefore represent relative model evidence rather than absolute measures of image quality. Consequently, direct comparisons of reliability values across different patients may not be meaningful. The combination of reliability estimates and hierarchical attention weights may offer a means of examining which observations contribute to patient-level predictions; however, their clinical interpretability and agreement with expert assessments require further investigation.

Limitations. This study has several limitations.
\begin{itemize}
    \item \textbf{Limited diagnostic scope.} Both tasks involved binary classification: COVID-19 detection in COVID-BLUeS and abnormal-versus-healthy classification in OpenPOCUS. The results may not generalize to multiclass etiological differentiation, subtle or early-stage abnormalities, or the identification of individual pulmonary conditions, such as pleural effusion, pneumothorax, and pulmonary edema. In particular, the positive class in OpenPOCUS encompasses heterogeneous etiologies, preventing conclusions about performance for any individual condition.
    \item \textbf{Limited clinical generalizability.} Both datasets were collected in general respiratory and COVID-19-related settings. Although they differ in cohort characteristics and acquisition conditions, the performance of RA-HMIL in other clinical contexts, particularly longitudinal disease monitoring and treatment-related pulmonary complications, remains unknown.
    \item \textbf{Frozen foundation-model representations.} The ultrasound foundation model was used as a frozen feature extractor. Consequently, the potential benefits of adapting its pretrained representations to the target diagnostic tasks were not investigated.
\end{itemize}

\textbf{Future directions.} Future studies should evaluate RA-HMIL across independent datasets and broader clinical populations, including patients with pleural effusion, pneumothorax, and pulmonary edema, to investigate its ability to distinguish among different pulmonary abnormalities. Multiclass classification and external validation would provide a more comprehensive assessment of its diagnostic utility. In addition, parameter-efficient fine-tuning strategies, such as Low-Rank Adaptation (LoRA), could be explored to adapt ultrasound foundation-model representations to patient-level diagnostic objectives while limiting additional computational and memory requirements. Beyond cross-sectional classification, the hierarchical and variable-length structure of LUS examinations may also be relevant to longitudinal monitoring applications. One potential direction is the assessment of radiation-induced lung injury, including radiation pneumonitis, where ultrasound findings may be subtle, evolving, and spatially heterogeneous. However, evaluating such applications would require dedicated longitudinal cohorts with appropriate clinical and imaging follow-up. The present study provides a methodological foundation for exploring these extensions but does not directly investigate longitudinal monitoring or radiation-induced pulmonary complications.

\section{Conclusion}
We proposed RA-HMIL, a reliability-aware hierarchical MIL framework for patient-level LUS diagnosis. By integrating ultrasound foundation model representations with temporal and spatial Transformers, RA-HMIL captures complementary information across video frames and anatomical regions. Energy-based reliability estimation further facilitates the identification and aggregation of diagnostically informative observations. We evaluated RA-HMIL on COVID-19 detection and abnormal-versus-healthy classification; validation on broader diagnostic tasks and external cohorts is needed before clinical application. Experimental results across two LUS datasets indicate that RA-HMIL achieved higher patient-level discrimination than the compared MIL methods on both datasets.

\section*{Conflict of interests}
The authors declare no conflicts of interest.

\bibliographystyle{cas-model2-names}

\bibliography{references}



\end{document}